\documentclass[aps,prc,reprint,superscriptaddress,amsmath,amssymb,floatfix]{revtex4-2}
\usepackage{graphicx,booktabs,float}
\usepackage{newtxtext,newtxmath}
\usepackage{bm}
\usepackage{hyperref}
\hypersetup{colorlinks=true,linkcolor=blue,citecolor=blue,urlcolor=blue}
\newcommand{\ket}[1]{|#1\rangle}
\newcommand{\bra}[1]{\langle#1|}
\newcommand{\Tr}{\operatorname{Tr}}
\newcommand{\Thion}{$^{229}\mathrm{Th}^{3+}$}
\begin{document}
\setlength{\textfloatsep}{9pt plus 2pt minus 2pt}
\setlength{\floatsep}{8pt plus 2pt minus 2pt}
\setlength{\intextsep}{8pt plus 2pt minus 2pt}
\title{Physics-informed neural-network control of nuclear-isomer population transfer in $^{229}\mathrm{Th}^{3+}$}
\date{November 25, 2026}

\author{Yao Du}
\affiliation{School of Physics and Information Technology, Shaanxi Normal University, Xi'an 710119, China}

\author{Jian-Jian Cheng}
\email{chengjianjian@xupt.edu.cn}
\affiliation{School of Science, Xi'an University of Posts and Telecommunications, Xi'an 710121, China}
\begin{abstract}
In conventional invariant-based shortcuts to adiabaticity, control fields are constructed from coherent dynamics, and the effects of spontaneous emission are evaluated subsequently. For population transfer to the nuclear isomer of $^{229}$Th via the hyperfine electronic bridge in $^{229}\mathrm{Th}^{3+}$, it is particularly important to account for spontaneous emission in the control design, since the spontaneous-emission rate of the intermediate electronic state far exceeds the available laser coupling strengths. We show that different control fields constructed using Lewis--Riesenfeld invariants can achieve complete population transfer within the same duration in the coherent limit, yet yield markedly different transfer efficiencies in the presence of spontaneous emission. A physics-informed neural network (PINN) provides a natural framework for incorporating the dissipative equations of motion directly into the design of the control fields through the loss function. Independent master-equation propagation shows that, under the same peak-coupling constraints, the PINN fields yield higher transfer efficiencies than the invariant-based fields considered here, particularly at short transfer times.
\end{abstract}
\maketitle
\section{Introduction}
The nuclear isomer of $^{229}$Th, with an excitation energy of about 8.36 eV, is accessible to laser excitation. Its narrow natural linewidth and weak sensitivity to many external electromagnetic perturbations make the transition suitable for a nuclear clock \cite{r1,r2,r3,r4}. The dependence of the nuclear excitation energy on the electromagnetic and strong interactions also motivates the use of $^{229}$Th in precision tests of fundamental physics \cite{r5}. Efficient preparation of the isomer increases the fraction of ions available for spectroscopy and frequency measurements. For a nuclear clock operated in repeated cycles of preparation, interrogation, and readout, shortening the preparation time at a given transfer efficiency also increases the fraction of the cycle available for interrogation \cite{r2,r3,r4}.

Early determinations of the isomer energy from nuclear $\gamma$-ray spectroscopy \cite{r6}, direct detection of the isomer \cite{r7}, and measurements of its excitation energy \cite{r8,r10} established the basis for optical excitation. Resonant x-ray pumping provided an additional route to isomer preparation \cite{r9}. Laser-driven electron recollision and strong-field excitation have also been investigated as possible routes to the preparation of the nuclear isomer \cite{Wang2021ThRecollision,WangWang2023ThStrongField}. In 2024, direct laser excitation of the nuclear transition was demonstrated in solid-state hosts \cite{r11,r12}, and the transition frequency was measured relative to an optical atomic clock \cite{r13}. Laser spectroscopy of trapped $^{229m}$Th$^{3+}$ ions has also provided information on the hyperfine structure and lifetime of the isomer \cite{r14}. Measurements of the hyperfine structure in doubly charged ions also established the nuclear electromagnetic moments of the isomer \cite{thielking}. Spectroscopic studies of trapped ions are particularly relevant to an ion-based nuclear clock, in which electronic transitions can be employed for cooling, state preparation, and readout \cite{r2,r15}.

In addition to direct nuclear excitation, the electronic-bridge (EB) mechanism offers an indirect route to the preparation of the nuclear isomer \cite{r22,r23,r24,ebbilous,ebporsev}. The hyperfine interaction couples the nuclear and electronic degrees of freedom, allowing optical fields acting on the electron shell to induce transitions between states with different nuclear configurations \cite{WangFritzscheLi2025HEB}. In a two-photon EB scheme for \Thion, two laser fields with wavelengths near 300 nm can be used instead of direct excitation near 148 nm \cite{r25}. However, the intermediate electronic level has a much shorter lifetime than the nuclear isomer and can decay into levels not coupled by the two fields.

Wang \textit{et al.} developed a six-level quantum-optical model of the hyperfine EB that accounts for the dressed hyperfine states and electronic spontaneous emission \cite{r25}. Using stimulated Raman adiabatic passage (STIRAP), they obtained an isomeric population of 99.7\% in 140 ms. In STIRAP, the relative amplitudes of the two laser fields determine a dark state with no component in the radiating electronic level \cite{r26,r27}. During finite-time transfer, deviations from the dark state populate the intermediate level and allow spontaneous emission \cite{r28,r29,r30}. Shortcuts to adiabaticity provide a means of accelerating coherent population transfer \cite{r31,r34,r35,r36,Hatomura2024STA}. In particular, invariant-based inverse engineering has been used to construct analytical fields for fast population transfer in three-level systems \cite{r32,r33,TakahashiDynamicalInvariant,LaforgueChenGuerin2019}. Stimulated Raman shortcuts to adiabatic passage (STIRSAP) have also been developed using feasible counterdiabatic fields \cite{LiChen2016STIRSAP}. Liu \textit{et al.} applied STIRSAP to the hyperfine EB scheme, constructing the field correction from the coherent dynamics and substantially reducing the preparation time \cite{r37}.

In the standard Lewis--Riesenfeld (LR) inverse-engineering scheme, the freedom in specifying the intermediate evolution allows different control fields to achieve complete population transfer within the same duration. Although these fields give the same final population in the coherent limit, they can lead to substantially different populations of the intermediate state during the transfer. In the presence of spontaneous emission, the equivalence between these fields is lost, and their transfer efficiencies can differ markedly. This is particularly important in the hyperfine EB scheme of $^{229}\mathrm{Th}^{3+}$, where the spontaneous-emission rate of the intermediate electronic state is much larger than the available laser coupling strengths.

Rather than evaluating the effect of spontaneous emission after the control fields have been constructed, one can incorporate the dissipative dynamics directly into their design, as in optimal control of open quantum systems \cite{kochopen,schulteopen,goerzopen,LiuSugnyChenGuerin2023}. In the physics-informed neural network (PINN) approach, the equations of motion enter the loss function of a neural network \cite{r38,r39,gungordu,r40,r41}, so that dissipation can be incorporated directly into the control design without deriving new analytical inverse-engineering relations.

Here we first examine how spontaneous emission affects population transfer driven by different fields constructed from a coherent LR invariant. We then employ a PINN to determine the control fields directly from the dissipative equations of motion and compare the two control protocols under the same peak-coupling bounds.

\section{Model and dynamics}\label{sec:model}
\begin{figure}[!htbp]
\includegraphics[width=\columnwidth]{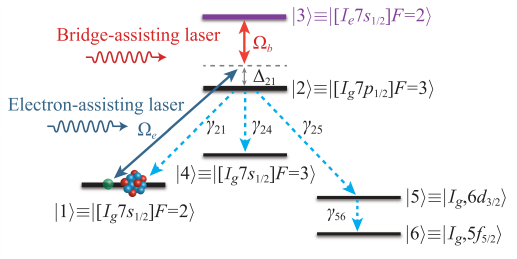}
\caption{Six-level hyperfine electronic-bridge scheme of $^{229}\mathrm{Th}^{3+}$. The two effective couplings $\Omega_e$ and $\Omega_b$ connect the three driven states. The decay channel $\gamma_{21}$ returns population to the initial state, while $\gamma_{24}$ and $\gamma_{25}$ transfer it outside the driven manifold. Reproduced from Fig. 2 of Ref.~\cite{r25}.}\label{fig:model}
\end{figure}
The six-level hyperfine EB scheme of \Thion\ is shown in Fig.~\ref{fig:model}. The initial state $\ket{1}$ and the target nuclear-isomer state $\ket{3}$ are coupled through the excited electronic state $\ket{2}$ by the electron-assisting and bridge-assisting lasers, respectively. Following Ref.~\cite{r25}, the three driven states are $\ket{1}=\ket{[I_g7s_{1/2}]F=2}$, $\ket{2}=\ket{[I_g7p_{1/2}]F=3}$, and $\ket{3}=\ket{[I_e7s_{1/2}]F=2}$, where $I_g=5/2$ and $I_e=3/2$ denote the nuclear spins and $F$ is the total angular momentum of the ion. The states $\ket{4}=\ket{[I_g7s_{1/2}]F=3}$, $\ket{5}=\ket{I_g,6d_{3/2}}$, and $\ket{6}=\ket{I_g,5f_{5/2}}$ account for population outside the driven manifold.

The density operator is defined as
\begin{equation}
 \rho(t)=\sum_{i,j=1}^{6}\rho_{ij}(t)\ket{i}\bra{j},
\end{equation}
where $\rho_{ij}=\bra{i}\rho\ket{j}$, $P_i=\rho_{ii}$ denotes the population of state $\ket{i}$, and $\rho_{ji}=\rho_{ij}^*$. In the rotating frame, the Hamiltonian of the three driven states reads (we set $\hbar=1$ throughout)
\begin{equation}\label{eq:H}
 H_c=\begin{pmatrix}0&\Omega_e&0\\\Omega_e&\Delta&\Omega_b\\0&\Omega_b&\delta\end{pmatrix}.
\end{equation}
Here $\Omega_e(t)$ and $\Omega_b(t)$ are the real effective couplings of the electron-assisting and bridge-assisting lasers, respectively; with this convention they are half of the Rabi frequencies of the two lasers. The detunings are $\Delta=E_2-E_1-\omega_e$ and $\delta=E_3-E_1-\omega_e-\omega_b$, where $E_i$ are the dressed-level energies in angular-frequency units and $\omega_e$ and $\omega_b$ are the laser angular frequencies. We consider exact resonance, $\Delta=\delta=0$, throughout the calculations.

The dynamics is described by the Lindblad master equation \cite{gks,lindblad}
\begin{equation}\label{eq:full}
 \dot\rho=-i[H,\rho]+\sum_{\mu}\left(L_\mu\rho L_\mu^\dagger-\frac{1}{2}\{L_\mu^\dagger L_\mu,\rho\}\right),
\end{equation}
where $H=H_c\oplus 0_{3\times3}$ in the effective rotating-frame representation. The diagonal energies of the uncoupled states can be omitted for the initial condition considered here. The jump operators are $L_{21}=\sqrt{\gamma_{21}}\ket{1}\bra{2}$, $L_{24}=\sqrt{\gamma_{24}}\ket{4}\bra{2}$, $L_{25}=\sqrt{\gamma_{25}}\ket{5}\bra{2}$, and $L_{56}=\sqrt{\gamma_{56}}\ket{6}\bra{5}$. The rate $\gamma_{ij}$ describes spontaneous emission from $\ket{i}$ to $\ket{j}$. Following Refs.~\cite{r25,r37}, we take $\gamma_{21}/2\pi=35$ MHz, $\gamma_{24}/2\pi=28$ MHz, $\gamma_{25}/2\pi=100$ MHz, and $\gamma_{56}/2\pi=0.18$ MHz. For the bridge-assisting laser, a peak intensity of approximately $7.2\times10^7$ W/cm$^2$, comparable to those considered in previous studies \cite{r25,r37}, corresponds to an effective coupling of $\Omega_{\max}/2\pi=1.29$ MHz. Since the reduced dipole matrix element of the electron-assisting transition is about five orders of magnitude larger than that of the bridge-assisting transition \cite{r25}, the same effective coupling can be obtained with a much weaker electron-assisting laser. We therefore restrict the peak coupling of each field to $\Omega_{\max}$.

For the initial condition $\rho(0)=\ket{1}\bra{1}$, the coherences involving states $\ket{4}$, $\ket{5}$, and $\ket{6}$ remain zero, since the Hamiltonian couples only the first three states and each jump operator connects a single pair of levels. Thus the density matrix takes the form
\begin{equation}\label{eq:block}
\rho=\begin{pmatrix}
 P_1&\rho_{12}&\rho_{13}&0&0&0\\
 \rho_{12}^*&P_2&\rho_{23}&0&0&0\\
 \rho_{13}^*&\rho_{23}^*&P_3&0&0&0\\
 0&0&0&P_4&0&0\\0&0&0&0&P_5&0\\0&0&0&0&0&P_6
\end{pmatrix}.
\end{equation}
Denoting the upper-left block of Eq.~(\ref{eq:block}) by $\rho_c$, we obtain from Eq.~(\ref{eq:full})
\begin{equation}\label{eq:reduced}
 \dot\rho_c=-i[H_c,\rho_c]+\mathcal D_c(\rho_c),
\end{equation}
where
\begin{equation}\label{eq:rad}
\mathcal D_c(\rho_c)=\begin{pmatrix}
 \gamma_{21}P_2&-\Gamma\rho_{12}/2&0\\
 -\Gamma\rho_{21}/2&-\Gamma P_2&-\Gamma\rho_{23}/2\\
 0&-\Gamma\rho_{32}/2&0
\end{pmatrix},
\end{equation}
with $\Gamma=\gamma_{21}+\gamma_{24}+\gamma_{25}$. The total decay rate of the intermediate state exceeds the individual peak coupling by more than two orders of magnitude ($\Gamma/\Omega_{\max}\simeq126$), and the corresponding lifetime is $1/\Gamma\simeq0.976$ ns. Equation~(\ref{eq:reduced}) is closed because none of the three undriven states returns population to the driven manifold. The intermediate electronic state is retained explicitly. The external populations follow $\dot P_4=\gamma_{24}P_2$, $\dot P_5=\gamma_{25}P_2-\gamma_{56}P_5$, and $\dot P_6=\gamma_{56}P_5$.

Taking the trace of Eq.~(\ref{eq:reduced}), we obtain $\dot S=-\gamma_{\rm out}P_2$, where $S=\Tr\rho_c=P_1+P_2+P_3$ and $\gamma_{\rm out}=\gamma_{24}+\gamma_{25}$. With $S(0)=1$, the population lost from the driven manifold is
\begin{equation}\label{eq:loss}
 P_{\rm out}(t)=1-S(t)=\gamma_{\rm out}\int_0^t P_2(t')\,dt'.
\end{equation}
Here $P_{\rm out}(t)=P_4(t)+P_5(t)+P_6(t)$, and only $\gamma_{\rm out}$, rather than the total decay rate $\Gamma$ of the intermediate state, enters Eq.~(\ref{eq:loss}). The radiative return to $\ket{1}$ at rate $\gamma_{21}$ does not contribute directly to this loss, but affects the subsequent population dynamics through Eq.~(\ref{eq:rad}). In contrast, the decay from $\ket{5}$ to $\ket{6}$ changes only the distribution of the population outside the driven manifold.

For two-photon resonance, the instantaneous dark state of the Hamiltonian is
\begin{equation}\label{eq:dark}
 \ket{D(t)}=\frac{\Omega_b\ket{1}-\Omega_e\ket{3}}{\sqrt{\Omega_e^2+\Omega_b^2}},
\end{equation}
when the two couplings are not simultaneously zero. Varying their relative amplitudes rotates this state from $\ket{1}$ toward $-\ket{3}$. Exact following of a changing dark state is not possible in finite time with the two couplings in Eq.~(\ref{eq:H}) alone. In fact, Eq.~(\ref{eq:reduced}) gives $\dot P_3=2\Omega_b\operatorname{Im}\rho_{23}$, and positivity requires $|\rho_{23}|^2\le P_2P_3$. A vanishing $P_2$ throughout the evolution would therefore prevent any change in $P_3$.

\section{Invariant-based population transfer}\label{sec:lr}

\begin{figure}[!htbp]
\includegraphics[width=.94\columnwidth]{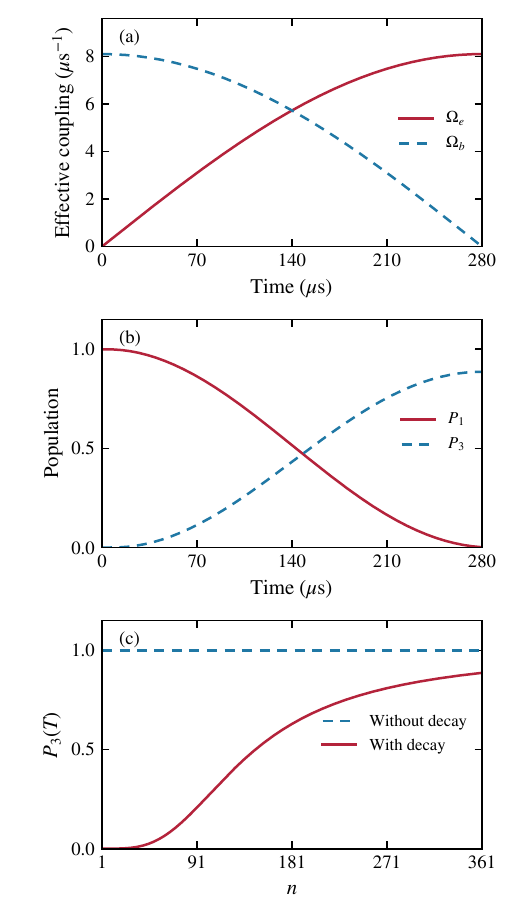}
\caption{Population transfer with the analytical invariant-based fields. (a) Effective couplings given by Eq.~(\ref{eq:lr}); (b) initial- and target-state populations for $n=361$; (c) final isomeric population as a function of the integer $n$ with and without spontaneous emission. The transfer duration is $T=280\,\mu$s in all panels. The populations in (b) are obtained from the six-level master equation, while the dissipative results in (c) are calculated from its exact reduction in Eq.~(\ref{eq:reduced}). In the absence of decay, Eq.~(\ref{eq:app_cond}) gives complete transfer for every positive integer $n$.}\label{fig:lr}
\end{figure}

The resonant Hamiltonian in Eq.~(\ref{eq:H}) has SU(2) dynamical symmetry, which allows the construction of analytical control fields using Lewis--Riesenfeld invariants in the absence of spontaneous emission \cite{r33,r49}. We consider Protocol 3 of Chen and Muga \cite{r33}, with the auxiliary angles $\vartheta(t)=\epsilon$ and $\beta(t)=\pi t/(2T)$, where $T$ is the transfer duration (see Appendix~\ref{app:lr}). With the effective-coupling convention adopted here, the analytical fields are
\begin{equation}\label{eq:lr}
\begin{aligned}
\Omega_e(t)&=\frac{\pi}{2T}\cot\epsilon\sin\left(\frac{\pi t}{2T}\right),\\
\Omega_b(t)&=\frac{\pi}{2T}\cot\epsilon\cos\left(\frac{\pi t}{2T}\right).
\end{aligned}
\end{equation}
For the initial state $\ket{1}$, interference of the three invariant modes gives complete population transfer in the absence of spontaneous emission when $\sin\epsilon=1/(4n)$, with $n=1,2,\ldots$ \cite{r33}; see Eq.~(\ref{eq:app_cond}) in Appendix~\ref{app:lr}. From the coherent solution in Appendix~\ref{app:lr}, we obtain the intermediate-state population
\begin{equation}\label{eq:p2coh}
 P_2^{\rm coh}(t)=\sin^2\epsilon\cos^2\epsilon\left[1-\cos\Bigl(\frac{\pi t}{2T\sin\epsilon}\Bigr)\right]^2,
\end{equation}
Its maximum, $P_{2,\max}^{\rm coh}=(4n^2)^{-1}[1-1/(16n^2)]$, decreases as $n^{-2}$ for large $n$. Thus, although the different values of $n$ give complete population transfer in the coherent limit, they lead to different intermediate-state dynamics. This equivalence in the final population is lost in the presence of spontaneous emission, as shown in Fig.~\ref{fig:lr}(c).

Increasing $n$ requires a larger combined coupling $\Omega_R=\sqrt{\Omega_e^2+\Omega_b^2}=(\pi/2T)\sqrt{16n^2-1}$. Under the peak-coupling bound $\Omega_{\max}$, the allowed integer is therefore restricted by
\begin{equation}\label{eq:nmax}
 n\le n_{\max}(T)=\Biggl\lfloor\frac{1}{4}\sqrt{1+\Bigl(\frac{2T\Omega_{\max}}{\pi}\Bigr)^{2}}\Biggr\rfloor.
\end{equation}
For the sampled transfer durations, the highest final population among the allowed integers is obtained at $n=n_{\max}(T)$. At $T=280\,\mu$s, the peak-coupling bound gives $n_{\max}=361$, and the corresponding fields yield an isomeric population of 88.67\%, as shown in Figs.~\ref{fig:lr}(a) and \ref{fig:lr}(b).

Even when $n$ is selected according to the dissipative transfer efficiency, the fields remain restricted to the analytical form in Eq.~(\ref{eq:lr}). We therefore use a PINN to determine the control fields directly from the dissipative equations of motion.

\section{Physics-informed neural-network control}\label{sec:pinn}

To determine the control fields using a PINN, we express the dissipative dynamics governed by Eq.~(\ref{eq:reduced}) in terms of nine real variables. The off-diagonal elements of the reduced density matrix are written as $\rho_{12}=a+ix$, $\rho_{13}=w+iv$, and $\rho_{23}=b+iq$. The state vector is $\bm z=(P_1,P_2,P_3,a,x,w,v,b,q)^{\mathrm T}$, and the control vector is $\bm u=(\Omega_e,\Omega_b)^{\mathrm T}$. For exact resonance, Eq.~(\ref{eq:reduced}) yields
\begin{equation}\label{eq:odes}
\begin{aligned}
\dot P_1&=-2\Omega_e x+\gamma_{21}P_2,\\
\dot P_2&=2\Omega_e x-2\Omega_b q-\Gamma P_2,\\
\dot P_3&=2\Omega_b q,\\
\dot a&=-\Omega_b v-\Gamma a/2,\\
\dot x&=\Omega_e(P_1-P_2)+\Omega_b w-\Gamma x/2,\\
\dot w&=\Omega_e q-\Omega_b x,\\
\dot v&=\Omega_b a-\Omega_e b,\\
\dot b&=\Omega_e v-\Gamma b/2,\\
\dot q&=\Omega_b(P_2-P_3)-\Omega_e w-\Gamma q/2.
\end{aligned}
\end{equation}
We express these equations as $\dot{\bm z}=A[\bm u(t)]\bm z$, where the real matrix $A$ is specified by the coefficients in Eq.~(\ref{eq:odes}) with the decay rates held fixed. The initial state corresponds to $\bm z_0=(1,0,\ldots,0)^{\mathrm T}$. For the initial state considered here and real resonant couplings, $a$, $v$, and $b$ vanish in the physical solution, but all nine variables are retained in the network used here.

\begin{figure}[!htbp]
\includegraphics[width=\columnwidth]{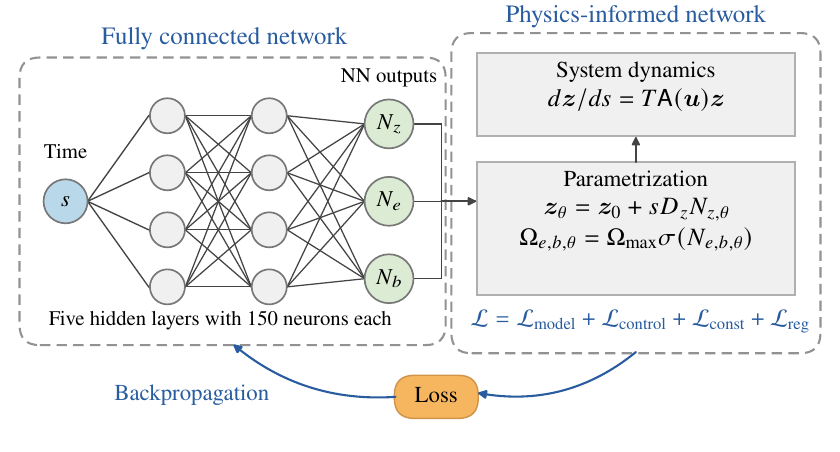}
\caption{PINN architecture for isomeric population transfer. The normalized time is supplied to a fully connected neural network, whose outputs determine the nine real state variables and the two effective couplings. The state and field parameterizations enter the four terms of the loss function.}\label{fig:pinn}
\end{figure}

The architecture is shown in Fig.~\ref{fig:pinn}. The normalized time $s=t/T$ is the input of a fully connected network with five hidden layers, each containing 150 neurons with sine activation. The output layer has eleven components: nine state outputs $\bm N_{z,\theta}$ and two field outputs $N_{e,\theta}$ and $N_{b,\theta}$. The subscript $\theta$ denotes the trainable weights and biases. To satisfy the initial condition identically, we use the hard-constraint parameterization \cite{r40}
\begin{equation}\label{eq:state}
 \bm z_\theta(s)=\bm z_0+sD_z\bm N_{z,\theta}(s),
\end{equation}
where $D_z$ is a diagonal matrix of state-output scales. The two fields are parameterized as
\begin{equation}\label{eq:field}
 \Omega_{j,\theta}(s)=\Omega_{\max}\sigma[N_{j,\theta}(s)],\qquad j=e,b,
\end{equation}
where $\sigma(y)=1/(1+e^{-y})$. Thus the control fields are positive and bounded by $\Omega_{\max}$. Their endpoint amplitudes are not prescribed. Equation~(\ref{eq:state}) imposes the initial state exactly but does not by itself enforce positivity of the density matrix.

The residual of the equations of motion in normalized time is
\begin{equation}\label{eq:res}
 \bm R_\theta(s)=\frac{d\bm z_\theta}{ds}-TA[\bm u_\theta(s)]\bm z_\theta(s).
\end{equation}
The derivative $d\bm z_\theta/ds$ is evaluated analytically by the chain rule. The total loss function is
\begin{equation}\label{eq:total}
 \mathcal L=\mathcal L_{\rm model}+\mathcal L_{\rm control}+\mathcal L_{\rm const}+\mathcal L_{\rm reg}.
\end{equation}
The model loss is
\begin{equation}\label{eq:model}
 \mathcal L_{\rm model}=\frac{1}{9N_s}\sum_{i=1}^{N_s}\sum_{k=1}^9\left[\frac{R_{\theta,k}(s_i)}{c_k}\right]^2,
\end{equation}
where $s_i$ are the collocation points, $N_s$ is their number, and the positive constants $c_k$ are the residual scaling factors for the nine equations. The state-output and residual scales listed in Table~\ref{tab:training} account for the different magnitudes of the state variables and their dynamical residuals, respectively.

For the intermediate-state population, the residual is
\begin{equation}\label{eq:p2res}
 R_{\theta,2}=\frac{dP_{2,\theta}}{ds}-T(2\Omega_{e,\theta}x_\theta-2\Omega_{b,\theta}q_\theta-\Gamma P_{2,\theta}).
\end{equation}
The spontaneous-emission term in Eq.~(\ref{eq:odes}) thus enters the model loss directly.

To maximize the population of the nuclear isomeric state at the final time, we define the control loss as
\begin{equation}\label{eq:control}
 \mathcal L_{\rm control}=\eta[1-P_{3,\theta}(1)]^2.
\end{equation}
Here, $\eta$ is the weight of the control loss. To suppress the residual populations in states $\ket{1}$ and $\ket{2}$ at the final time, we introduce the constraint loss
\begin{equation}\label{eq:const}
 \mathcal L_{\rm const}=\eta_c[P_{1,\theta}^2(1)+P_{2,\theta}^2(1)].
\end{equation}
Here, $\eta_c$ is the weight of the constraint loss. For a physical trajectory, Eq.~(\ref{eq:loss}) gives $1-P_3(T)=P_1(T)+P_2(T)+P_{\rm out}(T)$, so the final target-population deficit accounts for both residual population in the driven manifold and irreversible population loss. Finally, the field regularizer is
\begin{equation}\label{eq:reg}
 \mathcal L_{\rm reg}=\frac{\lambda_{\rm reg}}{N_s}\sum_{i=1}^{N_s}\frac{\Omega_{e,\theta}^2(s_i)+\Omega_{b,\theta}^2(s_i)}{\Omega_{\max}^2},
\end{equation}
where $\lambda_{\rm reg}$ is its weight. This term penalizes large effective couplings rather than the optical energy of the two lasers.

\begin{figure}[!htbp]
\includegraphics[width=.94\columnwidth]{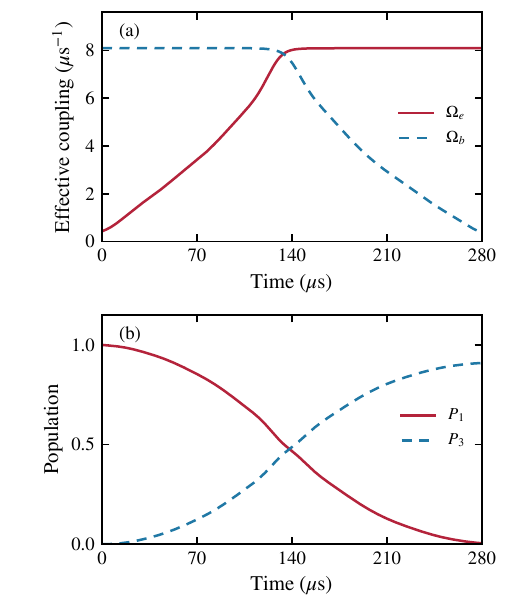}
\caption{Six-level population transfer with the PINN fields. (a) Effective couplings $\Omega_e$ and $\Omega_b$; (b) populations of the initial and isomeric states. The populations are calculated from the full six-level master equation. The transfer duration is $T=280\,\mu$s.}\label{fig:transfer}
\end{figure}

\begin{figure}[!htbp]
\includegraphics[width=.91\columnwidth]{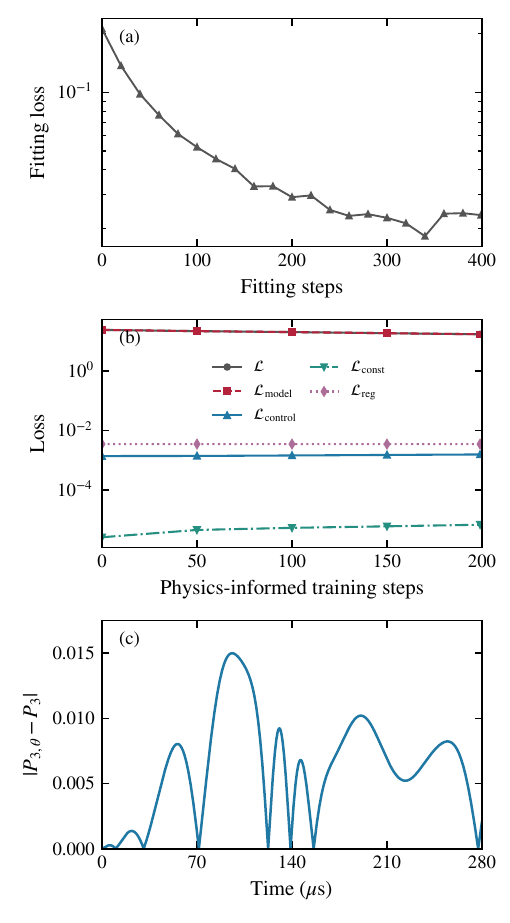}
\caption{Training and accuracy of the PINN. (a) Reference-fitting loss. (b) Total physics-informed loss and its components at selected training steps. (c) Absolute difference between the target-state populations predicted by the network and obtained from independent six-level propagation. The transfer duration is $T=280\,\mu$s.}\label{fig:training}
\end{figure}

To initialize the network for the stiff dissipative dynamics, we construct near-dark reference fields and obtain the corresponding state trajectory from the dissipative equations of motion. The reference fields are parameterized as $\Omega_e^{\rm ref}=\Omega_R\sin\chi$ and $\Omega_b^{\rm ref}=\Omega_R\cos\chi$, where $0<\chi<\pi/2$ is the mixing angle. For a given $\chi$, we choose the largest combined coupling allowed by the individual amplitude bounds,
\[
 \Omega_R=\frac{\Omega_{\max}}{\max(\sin\chi,\cos\chi)}.
\]
Motivated by a near-dark-state estimate of radiative loss, we choose the angular profile according to
\begin{equation}\label{eq:reference}
 \frac{\displaystyle\int_0^{\chi(t)}\!\frac{\max(\sin\varphi,\cos\varphi)}{\sqrt{1-r\sin^2\varphi}}\,d\varphi}
 {\displaystyle\int_0^{\pi/2}\!\frac{\max(\sin\varphi,\cos\varphi)}{\sqrt{1-r\sin^2\varphi}}\,d\varphi}
 =\frac{t+\tau_{\rm ref}}{T+2\tau_{\rm ref}},
\end{equation}
where $r=\gamma_{21}/\Gamma$ and $\tau_{\rm ref}=\Gamma/(2\Omega_{\max}^2)$ is the time offset used in constructing the reference fields. The reference state $\bm z_{\rm ref}$ is obtained by integrating the dissipative equations of motion with the reference control $\bm u_{\rm ref}=(\Omega_e^{\rm ref},\Omega_b^{\rm ref})^{\mathrm T}$ and the initial condition $\bm z(0)=\bm z_0$. In the initialization stage, we minimize
\begin{equation}\label{eq:fit}
\mathcal L_{\rm fit}=\langle|D_z^{-1}(\bm z_\theta-\bm z_{\rm ref})|^2\rangle+40\langle|\bm u_\theta-\bm u_{\rm ref}|^2\rangle/\Omega_{\max}^2,
\end{equation}
where $\langle|\cdot|^2\rangle$ denotes the mean of the squared values over the components of the corresponding vector and the sampled times. The fitting loss is used only during initialization. Subsequent training minimizes Eq.~(\ref{eq:total}), in which the state variables and control fields are determined jointly from the dissipative equations of motion.

For each transfer duration, the network is initialized using the corresponding reference trajectory. The learned control fields are then substituted into the six-level master equation (\ref{eq:full}) to obtain the population dynamics. The numerical implementation is described in Appendix~\ref{app:training}.

Figure~\ref{fig:transfer} shows the control fields obtained with the PINN and the corresponding population dynamics for $T=280\,\mu$s. As in STIRAP, the bridge-assisting field dominates initially, whereas the electron-assisting field dominates near the end of the transfer. Unlike the LR fields, for which the combined coupling is constant, the PINN fields have a larger combined coupling during the overlap of the two pulses.

The learned fields yield an isomeric population of 90.92\% with an accumulated radiative loss of 8.56\%, compared with 88.67\% and 11.12\% for the LR fields, respectively. Despite a larger peak intermediate-state population, the PINN fields yield a smaller time integral of this population and hence less radiative leakage [Eq.~(\ref{eq:loss})].

Figure~\ref{fig:training} shows the training losses and the deviation of the network-predicted population from independent master-equation propagation. Since the network parameterization does not enforce positivity or the trace bound of the reduced density matrix, we use the populations obtained from the six-level master equation.

\begin{figure}[!htbp]
\includegraphics[width=.96\columnwidth]{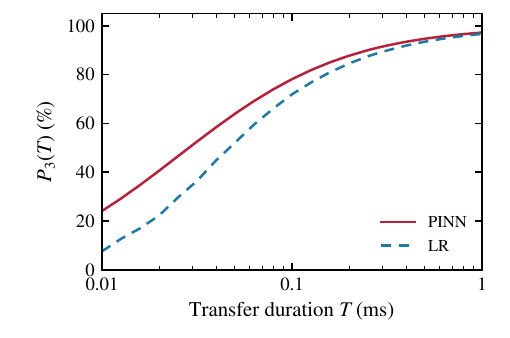}
\caption{Final isomeric population as a function of the transfer duration $T$ for the PINN and LR fields at $\Omega_{\max}/2\pi=1.29$ MHz. The populations are calculated from the six-level master equation.}\label{fig:duration}
\end{figure}
As shown in Fig.~\ref{fig:duration}, both protocols yield high transfer efficiencies at longer durations, whereas the difference in transfer efficiency between the two protocols is more pronounced at short transfer times.

\section{Discussion and conclusion}
In the presence of strong spontaneous emission, suppressing nonadiabatic transitions in the coherent dynamics does not necessarily minimize radiative loss. In the STIRSAP scheme of Liu \textit{et al.} \cite{r37}, the analytical correction to the fields is derived from a coherent effective Hamiltonian, while spontaneous emission is included in the subsequent evaluation of the pulse parameters.

Independent intensity bounds on the two fields can be incorporated into the parameterization of Eq.~(\ref{eq:field}). Frequency fluctuations, relative-phase fluctuations of the two fields, imperfect polarization, and additional magnetic sublevels may influence transfer in an experiment. The isomer lifetime is much longer than the preparation time, so its intrinsic decay is neglected.

We have investigated fast population transfer to the nuclear isomer of $^{229}$Th via the hyperfine electronic bridge in $^{229}\mathrm{Th}^{3+}$. Different control fields constructed using Lewis--Riesenfeld invariants can achieve complete population transfer within the same duration in the coherent limit, but their different intermediate-state dynamics lead to markedly different transfer efficiencies in the presence of spontaneous emission. The PINN approach allows the dissipative equations of motion to enter directly into the determination of the control fields through the loss function.

Under the same peak-coupling constraints, the PINN fields yield an isomeric population of 90.92\% in 280 $\mu$s, compared with 88.67\% for the LR fields. At the same peak-coupling bound and transfer duration, the STIRSAP protocol of Liu \textit{et al.} \cite{r37} yields 79.38\% with a large single-photon detuning, whereas the present PINN fields operate under resonant excitation. The advantage of the PINN fields over the LR fields is more pronounced at shorter transfer times. These results illustrate the importance of accounting for spontaneous emission in the design of control fields when the spontaneous-emission rate far exceeds the available laser coupling strengths, as in the hyperfine electronic bridge of $^{229}\mathrm{Th}^{3+}$.

\section*{Data availability}
The data that support the findings of this article are not publicly available upon publication because it is not technically feasible and/or the cost of preparing, depositing, and hosting the data would be prohibitive within the terms of this research project. The data are available from the authors upon reasonable request.

\begin{acknowledgments}
This work was supported by the Natural Science Foundation of Shaanxi Province (Grant No. 2025JCYBQN055) and the Youth Innovation Team of Shaanxi Universities (Grant No. 55324JP177).
\end{acknowledgments}

\appendix
\section{Invariant-based control of a resonant three-level system}\label{app:lr}
\begin{table*}
\caption{PINN training parameters for $T=280\,\mu$s. Here $d_k=(D_z)_{kk}$ and $c_k$ are the output and residual scales, respectively, grouped according to the state variables in Eq.~(\ref{eq:odes}). The loss weights are dimensionless.}\label{tab:training}
\begin{ruledtabular}
\begin{tabular}{lcc}
State variable & $d_k$ & $c_k$ \\
\hline
$P_1,P_3$ & $1$ & $1$ \\
$P_2$ & $4.01414\times10^{-7}$ & $10^{-2}$ \\
$a,v,b$ & $10^{-7}$ & $10^{-3}$ \\
$x$ & $6.27176\times10^{-4}$ & $10^4$ \\
$q$ & $5.06352\times10^{-4}$ & $10^4$ \\
$w$ & $0.6$ & $1$ \\
\hline
\multicolumn{2}{l}{Training parameter} & Value \\
\hline
\multicolumn{2}{l}{Hidden layers; neurons per layer} & $5;\ 150$ \\
\multicolumn{2}{l}{Activation function} & Sine \\
\multicolumn{2}{l}{Random seed} & 3485 \\
\multicolumn{2}{l}{Reference-fitting updates} & 400 \\
\multicolumn{2}{l}{Reference-fitting learning rate} & $2\times10^{-4}$ \\
\multicolumn{2}{l}{Reference samples per update} & 256 \\
\multicolumn{2}{l}{Physics-informed updates} & 200 \\
\multicolumn{2}{l}{Physics-informed learning rate} & $5\times10^{-7}$ \\
\multicolumn{2}{l}{Collocation points per update} & 128 \\
\multicolumn{2}{l}{Control weight $\eta$} & 0.2 \\
\multicolumn{2}{l}{Constraint weight $\eta_c$} & 0.1 \\
\multicolumn{2}{l}{Field regularizer $\lambda_{\rm reg}$} & $2.8\times10^{-3}$ \\
\end{tabular}
\end{ruledtabular}
\end{table*}
We derive the analytical fields used in Eq.~(\ref{eq:lr}) following Protocol 3 of Chen and Muga \cite{r33}. In the absence of spontaneous emission and at $\Delta=\delta=0$, the Hamiltonian in Eq.~(\ref{eq:H}) has SU(2) dynamical symmetry. In our units ($\hbar=1$), a dimensionless Hermitian dynamical invariant $I(t)$ satisfies \cite{r49}
\begin{equation}\label{eq:app_inveq}
 \frac{\partial I}{\partial t}+i[H_c,I]=0.
\end{equation}
To construct the invariant, write $H_c=\Omega_e K_1+\Omega_b K_2$, with $K_1=\ket{1}\bra{2}+\ket{2}\bra{1}$, $K_2=\ket{2}\bra{3}+\ket{3}\bra{2}$, and $K_3=-i\ket{1}\bra{3}+i\ket{3}\bra{1}$. These operators obey $[K_1,K_2]=iK_3$ and cyclic permutations. A linear combination with a unit coefficient vector, $I=\cos\vartheta\sin\beta\,K_1+\cos\vartheta\cos\beta\,K_2+\sin\vartheta\,K_3$, gives the invariant ansatz
\begin{equation}\label{eq:app_inv}
 I=\begin{pmatrix}
 0&\cos\vartheta\sin\beta&-i\sin\vartheta\\
 \cos\vartheta\sin\beta&0&\cos\vartheta\cos\beta\\
 i\sin\vartheta&\cos\vartheta\cos\beta&0
 \end{pmatrix},
\end{equation}
where $\vartheta(t)$ and $\beta(t)$ are real auxiliary angles. Substitution of Eq.~(\ref{eq:app_inv}) into Eq.~(\ref{eq:app_inveq}) gives
\begin{align}
 \dot\vartheta&=\Omega_e\cos\beta-\Omega_b\sin\beta,\\
 \dot\beta&=\tan\vartheta(\Omega_e\sin\beta+\Omega_b\cos\beta).
\end{align}
For $0<\vartheta<\pi/2$, the fields can be expressed in terms of these angles as
\begin{align}\label{eq:app_e}
 \Omega_e&=\dot\beta\cot\vartheta\sin\beta+\dot\vartheta\cos\beta,\\\label{eq:app_b}
 \Omega_b&=\dot\beta\cot\vartheta\cos\beta-\dot\vartheta\sin\beta.
\end{align}
The couplings in Eqs.~(\ref{eq:app_e}) and (\ref{eq:app_b}) are half the corresponding Rabi frequencies in Ref.~\cite{r33}, in accordance with the Hamiltonian convention of Eq.~(\ref{eq:H}).

The orthonormal eigenvectors of $I(t)$ with eigenvalues $0$ and $\pm1$ are, in the ordered basis $(\ket{1},\ket{2},\ket{3})$,
\begin{equation}\label{eq:app_zero}
 \ket{\phi_0(t)}=\begin{pmatrix}
 \cos\vartheta\cos\beta\\-i\sin\vartheta\\-\cos\vartheta\sin\beta
 \end{pmatrix},
\end{equation}
\begin{equation}\label{eq:app_pm}
 \ket{\phi_\pm(t)}=\frac{1}{\sqrt{2}}\begin{pmatrix}
 \sin\vartheta\cos\beta\pm i\sin\beta\\
 i\cos\vartheta\\
 -\sin\vartheta\sin\beta\pm i\cos\beta
 \end{pmatrix}.
\end{equation}
The solution of the coherent Schr\"odinger equation is a superposition of invariant modes,
\begin{equation}\label{eq:app_sol}
 \ket{\psi(t)}=\sum_{\nu=0,\pm}C_\nu e^{i\alpha_\nu(t)}\ket{\phi_\nu(t)},
\end{equation}
where $C_\nu=\langle\phi_\nu(0)|\psi(0)\rangle$ and the LR phases are
\begin{equation}\label{eq:app_phase}
 \alpha_\nu(t)=\int_0^t\langle\phi_\nu(t')|i\partial_{t'}-H_c(t')|\phi_\nu(t')\rangle\,dt'.
\end{equation}
Protocol 3 uses $\vartheta(t)=\epsilon$ and $\beta(t)=\pi t/(2T)$, with $0<\epsilon<\pi/2$. Equations~(\ref{eq:app_e}) and (\ref{eq:app_b}) then reduce to Eq.~(\ref{eq:lr}). Unlike single-mode driving, the initial state is the bare state $\ket{1}$, not $\ket{\phi_0(0)}$. Thus $C_0=\cos\epsilon$ and $C_\pm=\sin\epsilon/\sqrt{2}$. For these fields, Eq.~(\ref{eq:app_phase}) gives
\begin{equation}\label{eq:app_endphase}
 \alpha_0(t)=0,\qquad \alpha_\pm(t)=\mp\frac{\beta(t)}{\sin\epsilon}.
\end{equation}
At $t=T$, the transfer amplitude to $-\ket{3}$ is therefore
\begin{equation}\label{eq:app_amp}
 -\langle3|\psi(T)\rangle=\cos^2\epsilon+\sin^2\epsilon\cos\left(\frac{\pi}{2\sin\epsilon}\right).
\end{equation}
Complete coherent transfer is obtained when the three modes interfere constructively, which occurs for
\begin{equation}\label{eq:app_cond}
 \sin\epsilon=\frac{1}{4n},\qquad n=1,2,\ldots.
\end{equation}
The dissipative evolution of these fields is calculated using Eq.~(\ref{eq:full}) or its exact reduction, Eq.~(\ref{eq:reduced}), with the integer restricted by Eq.~(\ref{eq:nmax}).

For the bare initial state $\ket{1}$, the intermediate-state amplitude of the coherent solution is $\langle2|\psi(t)\rangle=i\sin\epsilon\cos\epsilon[\cos(\beta/\sin\epsilon)-1]$. Taking the squared modulus of the intermediate-state amplitude gives Eq.~(\ref{eq:p2coh}) in the main text.

\section{Numerical implementation of the PINN}\label{app:training}
The network architecture, scaling factors, loss weights, and training parameters are listed in Table~\ref{tab:training}. The reference trajectories are sampled at 1001 equally spaced times. Training is performed in double precision using the Adam optimizer with $\beta_1=0.9$, $\beta_2=0.999$, and $\epsilon_{\rm Adam}=10^{-8}$. At each physics-informed update, the collocation points are independently perturbed within half the grid spacing and restricted to the normalized time interval.

For each transfer duration, the reference fields are constructed from Eq.~(\ref{eq:reference}), and the corresponding state trajectory is obtained by propagating the six-level master equation~(\ref{eq:full}) and extracting the nine state variables. Training starts from a common pretrained network and proceeds with the settings listed in Table~\ref{tab:training}. The output scales of $P_2$, $x$, and $q$ are taken as the larger of their pretrained values and the corresponding maximum absolute values along the reference trajectory. The output-layer parameters are rescaled to preserve the state predictions before training.

The learned fields are sampled at 4001 normalized times and interpolated using a shape-preserving piecewise cubic scheme. The six-level master equation is integrated using a backward differentiation formula with relative and absolute tolerances of $10^{-10}$ and $10^{-13}$, respectively. At $T=280\,\mu$s, the maximum deviation of the network-predicted target-state population is $1.50\times10^{-2}$, and the minimum eigenvalue of the network-predicted reduced density matrix is $-1.02\times10^{-2}$ on the sampled grid. Tightening the tolerances changes the final populations by less than $2\times10^{-9}$, and the trace error of the propagation is below $10^{-14}$.

\renewcommand{\bibfont}{\small\linespread{0.96}\selectfont}

\end{document}